\documentclass[aps,prx,10pt,amsmath,amssymb,floatfix,superscriptaddress,notitlepage,twocolumn]{revtex4-2}
\usepackage[T1]{fontenc}
\usepackage{hyperref}
\usepackage{graphicx}
\usepackage{dcolumn}
\usepackage{bm}
\usepackage{braket}
\usepackage{amsfonts}
\usepackage{amssymb}

\begin{document}

\title{Spin control and tunnel-sign engineering in vertically-stacked germanium quantum dots}

\author{Biel Martinez}
\email{biel.martinezidiaz@cea.fr}
\affiliation{Univ. Grenoble Alpes, CEA, Leti, F-38000, Grenoble, France.}
\author{Yann-Michel Niquet}
\affiliation{Univ. Grenoble Alpes, CEA, IRIG-MEM-L Sim, Grenoble, France.}
\author{Jos\'e C. Abadillo-Uriel}
\email{jc.abadillo.uriel@csic.es}
\affiliation{Quantum Advanced Research Center (QuARC), Consejo Superior de Investigaciones Cient{\'i}ficas (CSIC), Sor Juana In{\'e}s de la Cruz 3, 28049 Madrid, Spain}
\affiliation{Instituto de Ciencia de Materiales de Madrid (ICMM), Consejo Superior de Investigaciones Científicas (CSIC), Sor Juana Inés de la Cruz 3, 28049 Madrid, Spain}

\date{\today}

\begin{abstract}
Ge double quantum wells have been proposed as a route to unlocking quantum dot stacking along the third spatial dimension. However, independent electrostatic control of the two wells is difficult to achieve, as both are controlled by the same gate layout deposited on top. This makes the choice of design parameters critical for reaching an accessible double quantum dot regime along the vertical direction.  In this work, we optimize the heterostructure design and establish design rules that maximize the accessible double quantum dot regime. We further investigate the $g$ tensors and electric spin manipulation in the double quantum dot system, showing enhanced qubit performance for both the top and bottom quantum dots when operated close to the charge anticrossing. We additionally demonstrate that the sign of vertical tunnel coupling can be engineered with barrier thickness and lateral confinement. We use this mechanism to design four-dot plaquettes with vertical tunnel couplings of opposite sign, in which two holes form a triplet ground state at zero magnetic field that can be switched electrically to a singlet. This establishes the sign of tunneling as a control knob for fermionic quantum simulations with Ge quantum dots.

\end{abstract}

\maketitle

\section{\label{sec:intro}Introduction}

Hole spin qubits in germanium heterostructures have emerged as a strong candidate platform for quantum computation and simulation, owing to a combination of favorable properties \cite{Scappucci2021,Hendrickx2021,Hendrickx2024,Borsoi2024,John2025,farina2025,dijkema2026,Jirovec2026}. The intrinsic spin-orbit coupling of the valence band enables full electrical control of the spin without the need for micromagnets \cite{John2025,Martinez2024,Uriel2023}. The small effective mass of holes in Ge relaxes fabrication requirements, allowing for larger dot pitches and easier device integration \cite{Scappucci2021MRS}. Furthermore, the distance of the active Ge layer from defective amorphous materials offers key advantages in terms of charge noise and device-to-device variability \cite{Lodari2021,Massai2024,Stehouwer2023, Martinez2022,Martinez2024,martinez2026, Tosato2026}.

These advantages have translated into rapid experimental progress. Qubit arrays have grown from initial demonstrations with 2--4 qubits \cite{Hendrickx2020,Hendrickx2021} to current experiments with up to 18 qubits \cite{John2025,dijkema2026}. This scaling has been accompanied by a deeper understanding of the underlying physics \cite{Martinez2024,Uriel2023,Rodriguez2026}, including optimal device design rules \cite{mauro2025,Martinez2024,shojaei2026}, the existence of decoherence sweet spots \cite{Hendrickx2024, Mauro2024}, and high-fidelity single- and two-qubit operation \cite{Hendrickx2024,John2025, dijkema2026}. Spin-orbit coupling has also been leveraged for alternative spin manipulation schemes, such as hopping spin qubits \cite{Wang2024,Martinez2026-squeezing,sempere2026} and singlet-triplet qubits \cite{Jirovec2021,Zhang2025,Tsoukalas2026}, as well as for coherent spin shuttling \cite{vanRiggelen2024,Bosco2024,ademi2026}.

Ge heterostructures are, by design, planar, and the growth in qubit number has so far taken place within the two-dimensional plane of a single Ge layer. However,  the finite height of the SiGe barrier allows for tunneling when several Ge layers are stacked, opening a route to leveraging the vertical dimension for the stacking of quantum dots \cite{Tosato2022,Tidjani2023, denora2026}. Despite the anticipated challenges in achieving individual charge and spin control in such geometries, vertically-stacked quantum dot and qubit arrays have already been demonstrated experimentally \cite{Tidjani2023, Ivlev2024, Tidjani2025, denora2026}. Recent theoretical proposals further highlight the rich physics accessible in these systems, including the possibility of hosting heavy- and light-hole states in the top and bottom layers of vertically-stacked Ge wells \cite{gyorgy2026,valvo2026}.

The tight control of confinement, occupation, and tunnel coupling in Ge devices also provides a basis for extending these devices toward fermionic quantum simulation~\cite{farina2025, Jirovec2026, Wang2023, Hsiao2024}. An additional control knob over tunnel coupling signs would add a degree of freedom to the usual control of hopping magnitudes and site energies, and enable analog simulation of correlated electronic models \cite{Hensgens2017,Dehollain2020}. The sign of an isolated tunnel coupling is a basis convention: at zero magnetic field, a suitable choice of the Kramers states on each dot makes it real, positive, and pseudospin-conserving. This choice cannot be made for all of the links of a closed loop at once, and the product of the tunnel couplings around the loop is basis independent. An odd number of negative links produces a $\pi$ loop phase, changing the kinetic Hamiltonian without an applied magnetic field. For interacting particles, this interference can alter the preferred spin and charge configuration~\cite{Haerter2005, Dehollain2020, Lebrat2024, Woods2025}.  

Such tunnel sign engineering has several precedents. Static photonic lattices can obtain negative couplings from orbital-mode parity \cite{Schulz2022, Keil2016}; lattice shaking and phase-controlled Bragg transitions provide tunable effective hopping signs or phases in atomic simulators \cite{Struck2011,An2017}. Atomic platforms also provide experimental realizations of interacting Fermi--Hubbard models, where kinetic frustration induced by dopant motion gives rise to distinct magnetic correlations \cite{Lebrat2024}. For electron quantum dots in silicon, valley interference already provides an intrinsic route to nontrivial loop signs \cite{Woods2025}.

In this work, we perform numerical simulations to establish the design rules -- namely, the thicknesses of the different layers in the heterostructure stack -- required to obtain an experimentally accessible double quantum dot regime. We then investigate opportunities for quantum computation and simulation. First, we explore the performance of the vertically-stacked double quantum dot (QD) as a qubit. We show that driving the spin close to the charge anticrossing enables improved qubit operation. Then, we show that Ge double quantum wells provide the required tunability over the tunnel sign of vertical links. We connect this sign pattern to the electrical tunability of the ground state spin character of doubly occupied $2\times2$ plaquettes, a starting point for kinetic-frustration studies. Taken together, these results show that unlocking the third spatial dimension in Ge heterostructures gives access to unusual spin physics and opportunities for quantum manipulation and simulation.

\section{\label{sec:metho}Methodology}

\begin{figure}[t!]
\centering
\includegraphics[width=0.98\columnwidth]{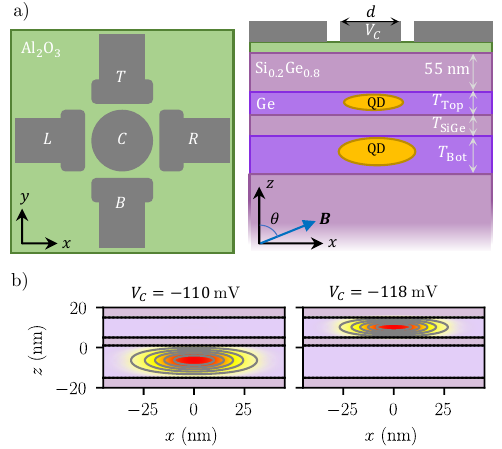}
\caption{Device structure. a) Illustrative cross sections of the simulated device, an $xy$ plane at the gate layout level (left panel) shows the gates (gray) and the gate dielectric (green); and an $xz$ plane shows the heterostructure layout, with the corresponding Ge (dark purple) and SiGe (light purple) layers. b) Cross section of the ground state wavefunction of a single-hole QD in the heterostructure device in a) with $T_{\rm Top}=10$ nm and $T_{\rm Bot}=16$ nm when hosted at the bottom well ($V_C=-110$ mV) and at the top well ($V_C=-118$ mV).}
\label{fig:dev}
\end{figure}

We perform three-dimensional numerical simulations of a prototypical Ge double-well spin qubit device. Two device cross sections are illustrated in Fig. \ref{fig:dev}a. We use the cubic axes $x\parallel[100]$, $y\parallel[010]$, and $z\parallel[001]$, as in Ref.~\cite{Uriel2023}. The device is grown on a thick $\rm Si_{0.2}Ge_{0.8}$ buffer (200 nm in our simulations), which lies on top of a Si substrate (kept grounded throughout this study). We assume the SiGe buffer to retain residual strains of $\varepsilon_{xx}=\varepsilon_{yy}=\varepsilon_\parallel=+0.26\%$ and $\varepsilon_{zz}=\varepsilon_\perp=-0.197\%$. On top of this buffer, a lattice-matched, and therefore biaxially strained ($\varepsilon_\parallel=-0.61\%$ and $\varepsilon_\perp=+0.45\%$) Ge double quantum well is grown, with characteristic layer thicknesses $T_{\rm Top}$ and $T_{\rm Bot}$, separated by a $\rm Si_{0.2}Ge_{0.8}$ barrier of thickness $T_{\rm SiGe}$. A 55 nm top $\rm Si_{0.2}Ge_{0.8}$ layer separates the upper Ge well from the gate dielectric. The device features a simplified gate layout composed of a central $C$ gate with diameter $d=100$ nm and a set of lateral gates $L$, $R$, $T$, $B$, deposited on top of a 5 nm thick $\rm Al_2O_3$ dielectric layer. We further include the inhomogeneous cooldown strains induced by the mismatch in thermal expansion coefficients between the different materials \cite{Uriel2023,Corley-Wiciak2023}.

The simulation workflow proceeds as follows. We first discretize the device structure on a three-dimensional mesh, set the gate potentials, and solve Poisson's equation using the finite-volume method. We then discretize and diagonalize, using finite differences on the same mesh, a four-band Luttinger-Kohn Hamiltonian, obtaining the eigenenergies and eigenstates of the system at zero magnetic field. Finally, we employ the $g$-matrix formalism to compute the hole $g$ tensors \cite{Venitucci2018}. For the two-particle calculations, we compute the interacting two-hole states with the full configuration interaction (FCI) method in all Slater determinants built from 120 single-hole states, giving a basis of 7140 determinants \cite{AbadilloUriel2021FCI,Rodriguez2025FCI,rodriguez2026CNOT}. Following the methodology of Ref. \cite{Rodriguez2025FCI}, we build a dressed basis composed of low-lying eigenstates of the single-particle Hamiltonian at different bias points to be able to explore the large, multidimensional voltage space efficiently.

\section{\label{sec:res}Results and Discussion}

\begin{figure*}[t!]
\centering
\includegraphics[width=0.98\textwidth]{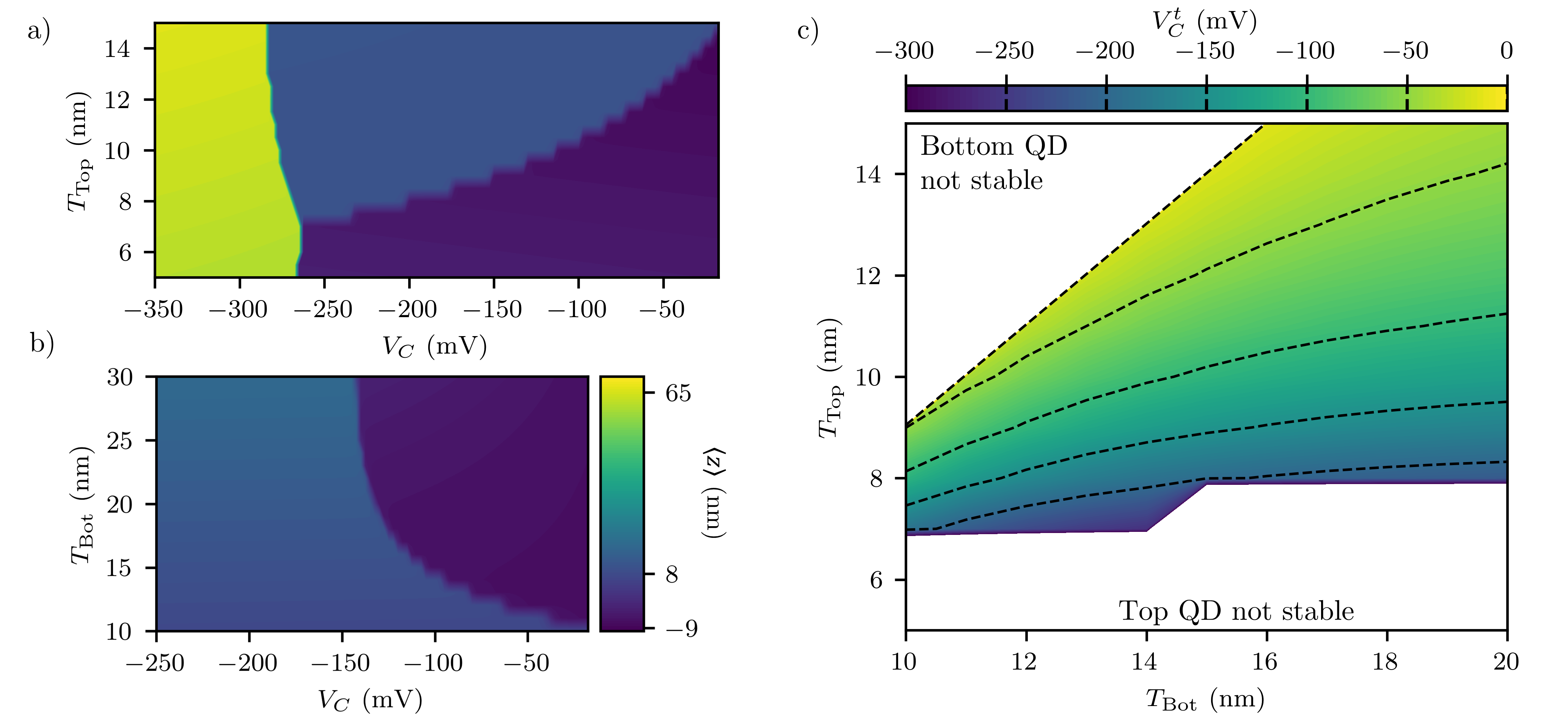}
\caption{Charge stability in the double-well heterostructure. a) Dependence of the average vertical position of the single-hole QD $\braket{z}$ as a function of $T_{\rm Top}$ and $V_C$ for a device with $T_{\rm Bot}=16$ nm and $T_{\rm SiGe}=4$ nm. b) Dependence of the average vertical position of the single-hole QD $\braket{z}$ as a function of $T_{\rm Bot}$ and $V_C$ for a device with $T_{\rm Top}=10$ nm and $T_{\rm SiGe}=4$ nm. c) Dependence of the charge transition voltage $V_C^t$ on $T_{\rm Top}$ and $T_{\rm Bot}$, for $T_{\rm SiGe}=4$ nm.}
\label{fig:charge}
\end{figure*}
We first explore charge stability in a singly-occupied vertically-stacked double QD and demonstrate the tunnel sign engineering in Sec.~\ref{sec:charge}. We then discuss the performance of this system as a qubit unit in Sec.~\ref{sec:Qbit}. Sec.~\ref{sec:plaquette} extends the tunnel-sign engineering to the magnetic states of doubly-occupied quadruple QD plaquettes, and to the prospects they bring for quantum simulation.

\subsection{\label{sec:charge}Charge stability and tunnel coupling}
The relative stability of the double well is governed by the layer geometry, notably the thicknesses of the two Ge layers, $T_{\rm Top}$ and $T_{\rm Bot}$ (see Fig. \ref{fig:dev}a), as well as by the thickness of the top SiGe layer (which governs the electrostatic control of the gate layout). In the following, we show results for a 55 nm thick top SiGe layer, in line with existing experimental demonstrations \cite{Hendrickx2021,denora2026}. We use $V_C$ to tune the double QD system, and leave all other gates grounded. We start by varying $T_{\rm Top}$ and $T_{\rm Bot}$ independently for $T_{\rm SiGe}=4$ nm. In Fig. \ref{fig:charge}a we show the dependence of the average vertical position of the QD ($\braket{z}$), computed from the hole ground-state wavefunction, for $T_{\rm Bot}=16$ nm. We arbitrarily set the origin of coordinates at the center of the double well.

The results reveal three distinct regions corresponding to different locations of the hole, separated by sharp transitions. The first, with $\braket{z}\approx -9$ nm (dark blue area), is stable for weak gate voltages and thin $T_{\rm Top}$, and corresponds to the QD being hosted in the bottom well. For $T_{\rm Top}>7$ nm, a stronger confining voltage $V_C$ instead drives a charge transition from the bottom to the top Ge layer ($\braket{z}\approx 8$ nm, light blue). Both charge states are illustrated in Fig. \ref{fig:dev}b. Interestingly, the accessible range of $V_C$ is limited by the appearance of a third charge state ($\braket{z}\approx 65$ nm, yellow), corresponding to the case where the vertical electric field is strong enough so that the hole instead localizes at the interface between the top SiGe layer and the gate dielectric.

This undesired third charge state constrains not only the accessible range of $V_C$, but also the minimal viable $T_{\rm Top}$. For $T_{\rm Top}<7$ nm, the QD cannot be stabilized in the top Ge well at all: the electric field required to confine it there is stronger than the field needed for it to escape the double well entirely and localize at the dielectric interface. A stable double quantum dot therefore requires $T_{\rm Top}>7$ nm, with $V_C$ remaining above approximately $-250$ mV \footnote{While the qualitative physics are general, the specific values quoted here are expected to shift if the top SiGe thickness is varied.}.

In Fig. \ref{fig:charge}b we fix $T_{\rm Top}=10$ nm and show the dependence of $\braket{z}$ on $T_{\rm Bot}$ and $V_C$ \footnote{Based on the results of Fig. \ref{fig:charge}a, we restrict $V_C>-250$ mV to prevent the QD from escaping the well.}. In the limit of $T_{\rm Bot}=10$ nm, the QD is stable only in the top Ge layer, and increasing $T_{\rm Bot}$ beyond 20 nm provides no further benefit, as the bottom layer is then too thick to induce additional vertical structural confinement. Moreover, retaining some degree of structural confinement remains useful, as it mitigates displacements and tilts of the QD \cite{kalo2026}.

Fig. \ref{fig:charge}c summarizes the discussed results. It shows the voltage at which the transition between the top and bottom wells occurs ($V_C^t$). The region where a double QD exists is bounded by the parameter ranges in which either the bottom well is unstable ($T_{\rm Bot}<T_{\rm Top}$) or the top well is unstable ($T_{\rm Top}$ too thin). Additionally, given the limited bias voltage window (between 0 and $-250$ mV), it is desirable for the charge stability regions to be symmetric, \textit{i.e.}, for the transition to occur near the middle of the window. Taking all these constraints into account, the optimal design for the thicknesses of the two Ge wells is $T_{\rm Top}=10$ nm and $T_{\rm Bot}=16$ nm. These parameters slightly differ from the first grown double-well heterostructures in Ref. \cite{Tosato2022}, where the top well was 7 nm thick; but actually coincide with the choice in Refs. \cite{Tidjani2023,denora2026}, where the vertically-stacked double QDs and spin qubit arrays have been experimentally demonstrated. 

\begin{figure}[t!]
\centering
\includegraphics[width=0.98\columnwidth]{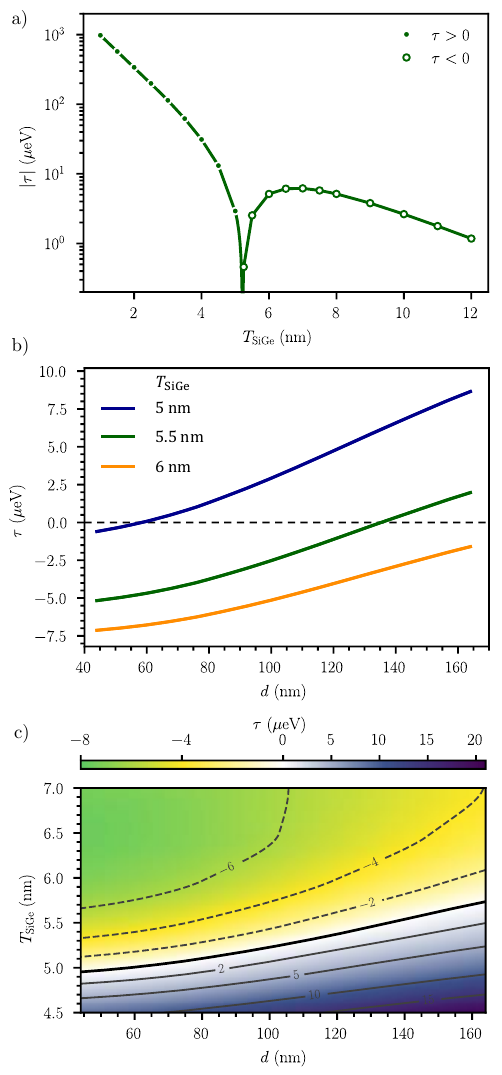}
\caption{Tunnel coupling in the double well heterostructure. a) Dependence of the magnitude of the tunnel coupling ($|\tau|$) on the thickness of the SiGe layer between the two Ge wells ($T_{\rm SiGe}$) for a double well with $T_{\rm Top}=10$ nm and $T_{\rm Bot}=16$ nm, and $d=100$ nm. b) Dependence of $\tau$ on the $C$ plunger gate diameter $d$ for $T_{\rm SiGe}=5$ (blue), 5.5 (green) and 6 nm (orange). c) Dependence of $\tau$ on both $T_{\rm SiGe}$ and $d$. $V_C$ is used to tune the double QD system, and all other gates are grounded.}
\label{fig:tc}
\end{figure}

We next examine the role of the SiGe layer thickness separating the two Ge quantum wells ($T_{\rm SiGe}$). Its primary effect is expected to be a modulation of the tunnel coupling ($\tau$) between the two QDs. The simulated dependence of $\tau$ on $T_{\rm SiGe}$ is shown in Fig. \ref{fig:tc}a. Strikingly, rather than the expected exponential decay, we observe a $|\tau|=0$ dip at $T_{\rm SiGe} \approx 5.25$ nm. This dip actually results from a cancellation between direct heavy-hole (HH) tunneling and a light-hole (LH)-mediated correction of opposite sign. Lateral confinement mixes HH and LH states, opening a virtual tunneling channel through the LH and leaving a net correction to the tunnel coupling that reads
\begin{equation}\label{eq:tunnel_main}
 \tau\simeq\tau_h-\frac{\hbar^2}{4m_0}\langle k_\parallel^2\rangle
 (\gamma_{h,a}-\gamma_{h,b}),
\end{equation}
where $\tau_h$ is the direct HH tunnel amplitude, $m_0$ is the free-electron mass, and $\gamma_{h,b}$ and $\gamma_{h,a}$ are the light-hole corrections to the ground (bonding) and excited (antibonding) states at the charge anticrossing, respectively. These LH corrections, characterized by $\gamma_{h,a/b}$, are the same terms that renormalize the in-plane effective mass of HH states \cite{Michal2021}. 

Since the LH mass along the growth direction is smaller, the LH correction $(\gamma_{h,a}-\gamma_{h,b})$ decays more slowly with barrier thickness than the direct HH tunneling $(\tau_h)$. Consequently, when the direct HH amplitude $\tau_h$ becomes small, the right-hand side correction can overtake it and reverse the sign of $\tau$. This same mechanism has also been shown to underlie bonding-antibonding ground-state reversals in vertically coupled III-V dots \cite{Climente2008,Doty2009}. The analytical expressions of $\gamma_{h,a/b}$, as well as more details on the effective model, are provided in Appendix \ref{app:tc}.

The results for $|\tau|$ in Fig.~\ref{fig:tc}a indeed capture the described trend. As a consequence of the LH correction, $|\tau|$ decays much more slowly than expected at large SiGe thicknesses, remaining as large as 1 $\mu$eV even at $T_{\rm SiGe}=12$ nm. Additionally, the tunnel coupling for thin SiGe layers is significantly larger than what is achievable in double QDs without a SiGe insertion between them. This is because the thin SiGe barrier effectively prevents the two QDs from merging while still allowing substantial overlap between their wavefunctions, yielding a markedly enhanced $\tau$. 

The sign of $\tau$ can actually be extracted from the simulations by expressing the effective charge Hamiltonian in the basis of maximally localized Wannier functions \cite{Rodriguez2026, kalo2026}. We fix the relative phase of the two localized orbitals such that $\tau$ is real, with $\tau>0$ ($\tau<0$) for bonding (antibonding) ground state wavefunctions at zero detuning, whose envelope has the same (opposite) sign in the two wells. Such analysis confirms the sign reversal (different markers in Fig.~\ref{fig:tc}a).

Interestingly, Eq. \eqref{eq:tunnel_main} also predicts a dependence of the tunnel correction on $\langle k_\parallel^2\rangle \propto 1/\ell_\parallel^2$ \textit{i.e.}, the in-plane size of the double quantum dot ($\ell_\parallel=\ell_x=\ell_y=\sqrt{\braket{y^2}-\braket{y}^2}$). Unfortunately, this parameter is not easily gate-tunable in a vertical double dot, as $V_C$ already controls vertical detuning. Alternatively, the $C$ gate diameter ($d$) offers a control knob for it. In Fig. \ref{fig:tc}b we provide the dependence of $\tau$ on $d$ for different $T_{\rm SiGe}$. We indeed find that $\tau$ changes sign for $d=60$ nm ($\ell_\parallel\approx15$ nm) when $T_{\rm SiGe}=5$ nm, and for $d=135$ nm ($\ell_\parallel\approx17$ nm) when $T_{\rm SiGe}=5.5$ nm. The dependence of $\tau$ on $d$ remains relatively weak (markedly weaker than on $T_{\rm SiGe}$), reflecting the weak variation of $\ell_\parallel$ with $d$. In Fig. \ref{fig:tc}c we provide the full two-dimensional characterization of $\tau$ as a function of $T_{\rm SiGe}$ and $d$, where we observe that $\tau=0$ is indeed reachable for $T_{\rm SiGe}\in [5,5.7]$ nm. 

The optimal choice of $T_{\rm SiGe}$ (and $d$) depends on the requirements in terms of $\tau$ of the target application. It must nonetheless account for the described bonding-antibonding physics in order to anticipate the tunnel coupling of a given heterostructure stack. For the spin-qubit analysis of Sec.~\ref{sec:Qbit}, we fix $T_{\rm SiGe}=4$ nm. In Sec.~\ref{sec:plaquette}, we instead exploit the dependence of the sign of $\tau$ on barrier thickness and lateral confinement to engineer opposite vertical signs in neighboring double QDs.

\subsection{Qubit metrics for quantum computation}\label{sec:Qbit}
In this section we explore the $g$ factors, electric-dipole spin resonance (EDSR) Rabi frequency, decoherence and quality factor of the singly-occupied vertically-stacked double QD.

\subsubsection{\label{sec:gfact}$g$ factors}

\begin{figure}[t!]
\centering
\includegraphics[width=0.98\columnwidth]{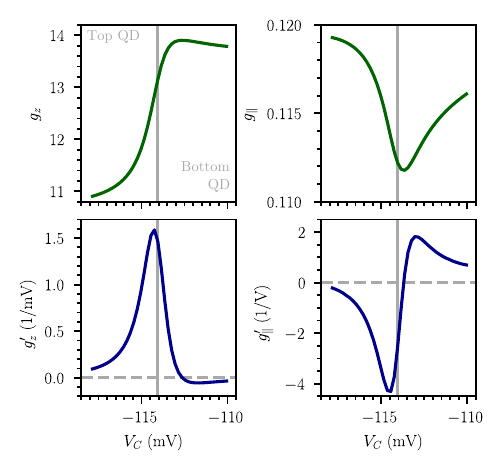}
\caption{Dependence of the out-of-plane ($g_z$) and in-plane ($g_\parallel$) $g$ factors and their derivatives ($g'_z$, $g'_\parallel$) on $V_C$, for a device with $T_{\rm Top}=10$ nm, $T_{\rm Bot}=16$ nm, and $T_{\rm SiGe}=4$ nm. The solid vertical lines mark the position of the double quantum dot anticrossing, and the horizontal dashed line marks the sweet-spot condition ($g'=0$).}
\label{fig:g}
\end{figure}

We first study the dependence of the $g$ factors on $V_C$, focusing on the region close to the charge transition anticrossing. We calculate the $g$ matrices as discussed in Sec. \ref{sec:metho} and obtain, in the appropriate magnetic and spin basis \footnote{We order the magnetic and pseudospin components as $(x,y,z)$. The Kramers states connect continuously to $J_z=\pm3/2$, with the phase convention of Ref.~\cite{Uriel2023}, so $g_{xx}=g_\parallel$ and $g_{yy}=-g_\parallel$. The same spin frame is used for $\hat{g}$ and its voltage derivative.},
\begin{equation}\label{eq:g}
    \hat{g}= \begin{pmatrix}
g_{\parallel} & 0 & 0 \\
0 & -g_{\parallel} & 0 \\
0 & 0 & g_{z}
\end{pmatrix}
\end{equation}
where $g_z$ and $g_\parallel$ are the out-of-plane and in-plane principal $g$ factors \footnote{Note that, due to the in-plane circular symmetry, the in-plane $g$ factors are degenerate.}. We also evaluate, via finite differences, the derivative of both $g$ factors with respect to $V_C$, which can reveal the presence of decoherence sweet spots. The results are shown in Fig. \ref{fig:g}.

The dependence of the $g$ factors on $V_C$ shows interesting features that go beyond a simple interpolation between the single-QD limits. $g_z$ exhibits a maximum on the bottom-well side of the charge anticrossing, while $g_\parallel$ displays a minimum closer to it. Both features originate mainly from spin-dependent magnetotunneling \cite{Rodriguez2026}: through the vector potential, the magnetic field modifies the HH-LH mixing and makes the interwell tunnel coupling depend on the spin. This adds to the $g$-tensor a term which is largest at the charge anticrossing and vanishes as the hole localizes on either well. The resulting correction enhances $g_z$ and reduces $g_\parallel$. Since the two wells have different local $g$-matrices, the $g$ factor minima/maxima are displaced from the bias of the charge anticrossing. Further details are provided in Appendix \ref{app:vector_pot}.

The maxima/minima on the effective $g$ factors give rise to bias points with vanishing $g$ factor derivative ($g'_z$, $g'_\parallel$), which, to first order, render the Larmor frequency insensitive to electrical fluctuations resembling those of $V_C$. These points occur when the QD is located in the bottom quantum well, and at slightly different values of $V_C$ for $g'_z$ and $g'_\parallel$. The ultimate decoherence sweet spot, however, requires minimizing the derivative of the effective $g$-factor $g^*=|\hat{g}\cdot \boldsymbol{B}|/|\boldsymbol{B}|$ with respect to any electrical fluctuation, not only those resembling $V_C$. We discuss the existence of these particular bias points in Sec.~\ref{sec:Q}.

\subsubsection{\label{sec:manip}Rabi frequency}

Having characterized the electrical dependence of the $g$ factors and their derivatives, we now turn to the electric-dipole spin resonance (EDSR) Rabi frequencies ($f_R$) of the double QD system. We consider qubits driven by a radiofrequency (RF) signal applied to the $C$ gate. To evaluate $f_R$, we compute the derivative of the $\hat{g}$ matrix in Eq. \eqref{eq:g} with respect to $V_C$ ($\hat{g}^\prime$), and use

\begin{equation}
    f_{R}=\frac{\mu_B V_\mathrm{ac}}{2h|\hat{g}\boldsymbol{B}|}\left|\hat{g}\boldsymbol{B}\times\hat{g}^\prime\boldsymbol{B}\right| \label{eq:fRg},
\end{equation}
where $\mu_B$ is the Bohr magneton, $h$ is the Planck constant, and $V_\mathrm{ac}$ is the amplitude of the drive.

Due to the symmetry of the $V_C$ drive, $\hat{g}'$ — expressed in the same basis as $\hat{g}$ in Eq. \eqref{eq:g} — is in fact diagonal,
\begin{equation}\label{eq:gp}
    \hat{g}'= \begin{pmatrix}
g_{\parallel}' & 0 & 0 \\
0 & -g_{\parallel}' & 0 \\
0 & 0 & g_{z}'
\end{pmatrix},
\end{equation}
with diagonal elements equal to those shown in Fig. \ref{fig:g}. The structure of $\hat{g}'$ corresponds to that of conventional $g$-TMR mechanisms \cite{martinez2026}. Indeed, although inhomogeneous electric \cite{Martinez2024} and strain \cite{Uriel2023} fields are included in the simulations and can in principle give rise to off-diagonal matrix elements, the drive does not induce any in-plane QD displacement, so $\hat{g}'$ remains diagonal. It is important to note, however, that disorder in realistic devices may break this symmetry and give rise to non-zero off-diagonal elements \cite{martinez2026}.

Given the in-plane degeneracy, we can arbitrarily constrain $\boldsymbol{B}=(B_x,B_y,B_z)$ to $B_y=0$, and define $\boldsymbol{B}=|\boldsymbol{B}| (\sin\theta,0,\cos\theta)$, with $\theta$ the angle of the magnetic field vector with respect to $z$ (see Fig. \ref{fig:dev}a). In this case, the Rabi frequency simplifies to
\begin{equation}\label{eq:fR_an}
    f_R=\frac{\mu_B V_\mathrm{ac}|\boldsymbol{B}|^2}{4h|\hat{g}\boldsymbol{B}|}|(g_z g_\parallel'-g_\parallel g_z')\sin(2\theta)|.
\end{equation}

From Eq. \eqref{eq:fR_an} it is clear that the anisotropy of $f_R$ follows that of standard $g$-TMR mechanisms \cite{Venitucci2018, Michal2021,martinez2026} (see Appendix~\ref{app:anisotropy} for a full cartography). It indeed vanishes for $\boldsymbol{B} \parallel x$ and $\boldsymbol{B} \parallel z$, and it is proportional to $|g_z g_\parallel'-g_\parallel g_z'|$. Given the large $g$ factor anisotropy, it is convenient to define the optimal magnetic field orientation ($\theta_{\rm max}$) under realistic experimental conditions as the one that maximizes $f_R/f_L$ \cite{Martinez2024}. In our case, $\theta_{\rm max} = \tan^{-1}(g_z/g_\parallel)\approx 89^\circ$. We keep this magnetic field orientation in the remainder of Sec.~\ref{sec:Qbit}.

\begin{figure}[t!]
\centering
\includegraphics[width=0.98\columnwidth]{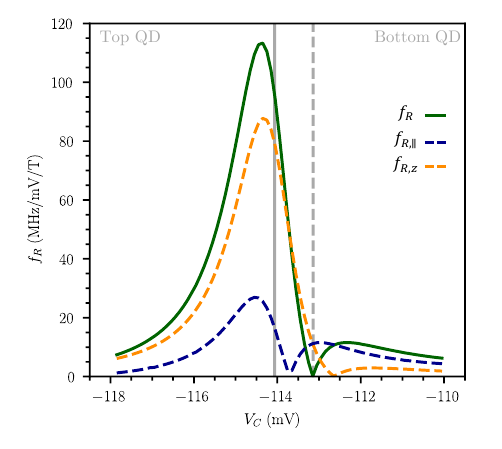}
\caption{Dependence of the Rabi frequency on $V_C$ for a device with $T_{\rm Top}=10$ nm, $T_{\rm Bot}=16$ nm and $T_{\rm SiGe}=4$ nm. Blue and orange dashed lines show the contribution to the total Rabi frequency from the in-plane and out-of-plane $g$ factor modulation, respectively. The vertical solid line marks the position of the anticrossing, and the vertical dotted line marks the zero-Rabi-frequency bias point.}
\label{fig:fR}
\end{figure}

Fig. \ref{fig:fR} shows the dependence of $f_R$ on $V_C$. Far from the charge anticrossing, we recover the $f_R\approx 5$ MHz/mV/T value usually reported for single QDs \cite{Uriel2023,Mauro2024,martinez2026}. Close to the anticrossing, however, we observe a marked enhancement of $f_R$. Indeed, right at the anticrossing the system operates in a flopping-mode encoding \cite{Benito2019, Croot2020, Mutter2021, yu2023strong, orekhov2026}, which is expected to yield an $f_R$ enhancement due to the large dipole. Interestingly, the maximum $f_R$ is not reached exactly at the charge transition. We additionally observe a specific bias point at $V_C=-113.15$ mV where $f_R=0$.

To better understand the origin of these features, we decompose the total $f_R$ into the two contributions appearing in Eq. \eqref{eq:fR_an}:
\begin{equation}\label{eq:fR_an_x}
    f_{R,\parallel}=\frac{\mu_B V_\mathrm{ac}|\boldsymbol{B}|^2}{4h|\hat{g}\boldsymbol{B}|}|g_z g_\parallel' \sin(2\theta)|,
\end{equation}
\begin{equation}\label{eq:fR_an_z}
    f_{R,z}=\frac{\mu_B V_\mathrm{ac}|\boldsymbol{B}|^2}{4h|\hat{g}\boldsymbol{B}|}| g_\parallel g_z'\sin(2\theta)|.
\end{equation}

The first term captures the Rabi frequency arising from modulations of the in-plane $g$ factor, while the second arises from the modulation of the out-of-plane one. As shown in Fig. \ref{fig:g}, $g_\parallel'$ and $g_z'$ generally have opposite sign, so their contributions to $f_R$ are mostly additive (see Eq. \eqref{eq:fR_an}). However, they both experience a change of sign at a slightly different bias, leaving a small bias window where the two contributions interfere destructively. Indeed, Fig. \ref{fig:fR} clearly shows that for $V_C \in [-113.7,-112.6]$ mV, $f_R=|f_{R,\parallel}-f_{R,z}|$, vanishing for $f_{R,\parallel}=f_{R,z}$. Such a bias point could be useful to mitigate crosstalk in multi-qubit arrays, since qubits could be electrically tuned to $f_R=0$ while idling.

This decomposition also reveals the dominant contribution to $f_R$ in each well. For the top well, the Rabi frequency is dominated by electrical modulation of the out-of-plane $g$ factor, whereas for the bottom well it is the modulation of the in-plane $g$ factor that dominates.

The explored EDSR spin manipulation in a strained Ge double well relies on the hybridization between two HH QDs, with LH states participating virtually. It complements existing heterostructure proposals based on switching between HH and LH ground states in different wells \cite{gyorgy2026,valvo2026}.

\subsubsection{Decoherence and optimal operation}\label{sec:Q}

The results shown in Fig. \ref{fig:g} hinted at the existence of sweet spots in $g_\parallel$ and $g_z$ for purely in-plane or out-of-plane magnetic fields, and for electric field fluctuations such as those resembling $V_C$. However, $f_R$ vanishes in these two limits, and $V_C$ may not necessarily capture all the different types of charge noise the qubit could be exposed to. In order to perform a more realistic analysis of decoherence under functional operating conditions, we fix the magnetic field at $\theta=89^\circ$ (to maximize $f_R$) and compute the derivative of the effective $g$ factor $g^*=|\hat{g}\cdot \boldsymbol{B}|/|\boldsymbol{B}|$ with respect to all device gates ($C$, $L$, $R$, $T$, $B$), so as to capture all relevant noise sources as representatively as possible. We then map charge noise onto effective gate voltage fluctuations to compute $T_2^*$ as
\begin{equation}\label{eq:Gamma2}
    \frac{1}{T^*_2} = \frac{ \sqrt{2} \pi \mu_B|\boldsymbol{B}|}{h} \sqrt{\sum_{\alpha} \left[ \delta V^{\rm rms}_{\alpha}  \frac{\partial g^*}{\partial V_{\alpha}} \right]^2}\,,
\end{equation}
where $\delta V^{\rm rms}_{\alpha}$ is the amplitude of the effective gate voltage fluctuations for gate $\alpha$. We set $\delta V^{\rm rms}=10$ $\mu$V for all gates.

\begin{figure}[t!]
\centering
\includegraphics[width=0.98\columnwidth]{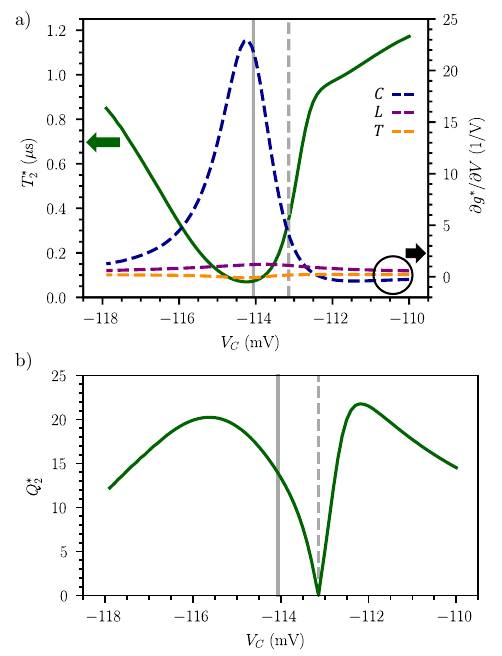}
\caption{a) Decoherence time as a function of $V_C$ for a device with $T_{\rm Top}=10$ nm, $T_{\rm Bot}=16$ nm and $T_{\rm SiGe}=4$ nm, a magnetic field orientation of $\theta=89^\circ$ and $|\boldsymbol{B}|=1$ T. The dashed lines correspond to the derivative of the effective $g$ factor with respect to the $C$, $L$, and $T$ gates, as defined in Fig. \ref{fig:dev}a. b) Dependence of the quality factor on $V_C$, for $V_\mathrm{ac}=1$ mV. In both panels, the vertical solid line marks the position of the anticrossing, and the vertical dotted line marks the zero-Rabi-frequency bias point.}
\label{fig:Q}
\end{figure}

In Fig. \ref{fig:Q}a we show the dependence of $\partial g^*/\partial V_{\alpha}$ on $V_C$ for the $C$, $L$, and $T$ gates \footnote{Note that, for symmetry reasons, the $L$/$R$ and $T$/$B$ gates have equivalent derivatives.}. The dominant contribution is clearly that of the $C$ gate, whose shape closely resembles $g'_z$ (see Fig. \ref{fig:g}). This follows from the large $g$ factor anisotropy, which essentially projects $g^*$ onto $g_z$ already for $\theta=89^\circ$. The $L$ and $T$ contributions are minor, but sufficient to wash out for $T_2^*$ the $\partial g^*/\partial V_{C}=0$ ``sweet spot''. As expected, $T_2^*$ is minimal at the charge anticrossing, but it asymmetrically improves nearby, offering enhanced coherence for the bottom well. This improvement does not outperform the single-QD limit, but it does limit the degradation of coherence as the anticrossing is approached, leaving its vicinity as a viable working point to benefit from the enhanced Rabi frequencies discussed in the previous section.

The ultimate metric to assess whether operation at or near the anticrossing is advantageous is the qubit quality factor. Combining the data from Figs. \ref{fig:fR} and \ref{fig:Q}a, we evaluate it as the number of $\pi$ rotations achievable within $T_2^*$,
\begin{equation}
    Q^*_2 = 2 f_R T_2^*.
\end{equation}
The resulting $Q_2^*$ as a function of $V_C$ is shown in Fig. \ref{fig:Q}b. Interestingly, the enhanced $f_R$ near the charge anticrossing outweighs the degraded coherence with respect to the single-QD limit, yielding optimal operation points for both the top and bottom QDs close to the anticrossing. In both cases, the quality factor peaks at around $Q_2^*=20$.

These results indicate that the vertical double-well architecture can be leveraged to drive Ge hole spin qubits via EDSR close to the charge anticrossing, achieving maximal quality factors at this operating point. It is also worth noting that individual qubits could be electrically shifted deep into the single-QD limit before and after spin manipulation, in order to limit their exposure to the bias region of reduced coherence, and thereby combine fast anticrossing-enhanced driving with idling at higher-coherence bias points.

\subsection{Tunnel-sign engineering for quantum simulation}\label{sec:plaquette}

The sign reversal of the vertical tunnel coupling discussed in Sec.~\ref{sec:charge} leads to many-body consequences when two neighboring vertical double QDs form a closed loop. When the vertical links have opposite signs, the ground state of the two-hole system can indeed become a triplet. In this section, we demonstrate the existence of such triplet ground states in two different geometries and discuss their implications for quantum simulation. 

Let us consider a doubly-occupied quadruple quantum dot system, arranged as a $2\times2$ plaquette in the $xz$ plane (Fig.~\ref{fig:plaquette_device}). Its sites are numbered clockwise, from the top-left dot ($i=1$) to the bottom-left dot ($i=4$). Keeping one Kramers pair per site, which acts as an effective spin $1/2$ (pseudospin), the low-energy physics is captured by the extended Hubbard model
\begin{equation}\label{eq:hubbard}
\begin{aligned}
 H_{\rm Hub}={}&\sum_{i\sigma}\epsilon_i n_{i\sigma}
 -\sum_{\langle ij\rangle,\sigma}
   \bigl(\tau_{ij}c^\dagger_{i\sigma}c_{j\sigma}+{\rm H.c.}\bigr)\\
 &+\sum_i U_i n_{i\Uparrow}n_{i\Downarrow}
 +\sum_{i<j}V_{ij}n_i n_j.
\end{aligned}
\end{equation}
Here $c^\dagger_{i\sigma}$ creates a hole with pseudospin $\sigma$ on site $i$, $n_{i\sigma}=c^\dagger_{i\sigma}c_{i\sigma}$, $n_i=\sum_\sigma n_{i\sigma}$, and $\epsilon_i$ is the on-site energy. The tunnel couplings $\tau_{ij}$ connect nearest neighbors along the four sides of the plaquette. The on-site and interdot Coulomb repulsions are $U_i$ and $V_{ij}$; the latter cannot be neglected because the two wells are only a few nanometers apart. This model remains qualitative as it neglects the diagonal couplings and the pseudospin rotations induced by spin-orbit coupling during tunneling.

The sign of an individual tunnel coupling has no physical meaning by itself. Reversing the sign of the orbital of one site, $c_{i\sigma}\to-c_{i\sigma}$, reverses the two couplings that connect this site to its neighbors and leaves all observables unchanged. Such redefinitions cannot, however, alter the phase accumulated around the loop,
\begin{equation}\label{eq:loop_phase}
 \varphi_\square=\arg(\tau_{12}\tau_{23}\tau_{34}\tau_{41}),
\end{equation}
because each site enters the product through two couplings. At zero magnetic field the couplings can be chosen real, and $\varphi_\square$ is either $0$ or $\pi$. A plaquette with an odd number of negative couplings therefore has $\varphi_\square=\pi$. Such a system can yield a triplet ground state when filled with two holes~\cite{Korkusinski2007}. 

A triplet ground state at zero magnetic field may seem at odds with the textbook result that the ground state of two electrons is a singlet \cite{LiebMattis1962}. That theorem, however, assumes a single-band Schr\"odinger Hamiltonian with the standard kinetic energy and local, spin-independent potentials. Its orbital ground state is then nodeless, hence symmetric under exchange, which requires $S=0$. The multiband HH-LH Hamiltonian lies outside these assumptions, in particular when virtual LH tunneling enables sign changes in the tunnel couplings. Its projection onto the four-site model can carry a $\pi$ loop phase, which invalidates the nodeless-ground-state argument even when tunneling conserves the pseudospin. A deeper discussion on the existence of triplet ground states in $2 \times 2$ plaquettes is provided in Appendix \ref{app:triplet}. Interestingly, a $\pi$ flux has also been identified as a mechanism to engineer triplet ground states with electron spins when low-lying valley states are involved, which breaks the single-band condition \cite{Woods2025}.

The results in Fig. \ref{fig:tc} suggest two ways of achieving a negative vertical tunnel coupling and $\pi$ flux in two neighboring vertical double quantum dots: by using different barrier thicknesses or different gate diameters. In the following, we perform two-particle full configuration interaction simulations of these systems to demonstrate the existence of triplet ground states and the electrical tunability of the ground-state spin character.

\subsubsection{Inhomogeneous barrier thickness}\label{sec:plaquette_barrier}

\begin{figure}[t!]
\centering
\includegraphics[width=0.98\columnwidth]{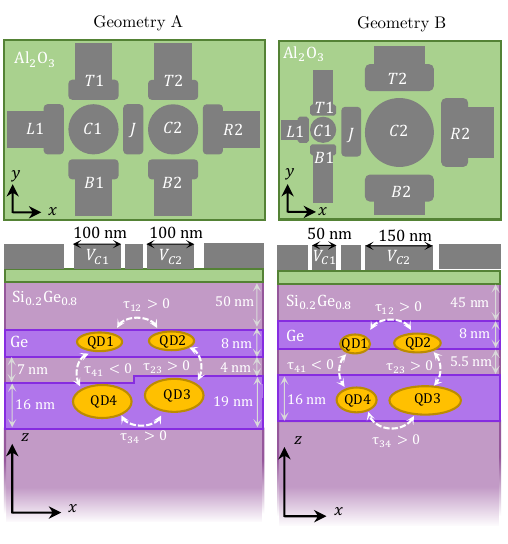}
\caption{Vertically-stacked quadruple QD devices with a negative tunnel link. a) $xy$ and $zx$ cross-sections of the stepped-barrier $\pi$-flux plaquette (Geometry A), with a representation of the four QDs and their respective tunnel links ($\tau$). The left vertical link is negative. The gate layout comprises two equivalent copies of the unit cell in Fig. \ref{fig:dev}, with 100 nm diameter plungers ($C1$ and $C2$) and a set of lateral gates ($L1$,$T1$,$B1$, $T2$, $B2$, $R2$, $J$) as control knobs for the four QD system. b)  $xy$ and $zx$ cross-sections of the uniform-barrier $\pi$-flux plaquette (Geometry B). The gate layout comprises two copies of the unit cell in Fig. \ref{fig:dev} yet with different gate layouts: with 50 nm and 150 nm gate diameter for $C1$ and $C2$, respectively. The surrounding gates are also scaled accordingly. The heterostructure comprises a 45 nm SiGe spacer, an 8 nm top Ge well, a uniform 5.5 nm SiGe barrier, and a 16 nm bottom Ge well.}
\label{fig:plaquette_device}
\end{figure}

\begin{figure}[t!]
\centering
\includegraphics[width=0.98\columnwidth]{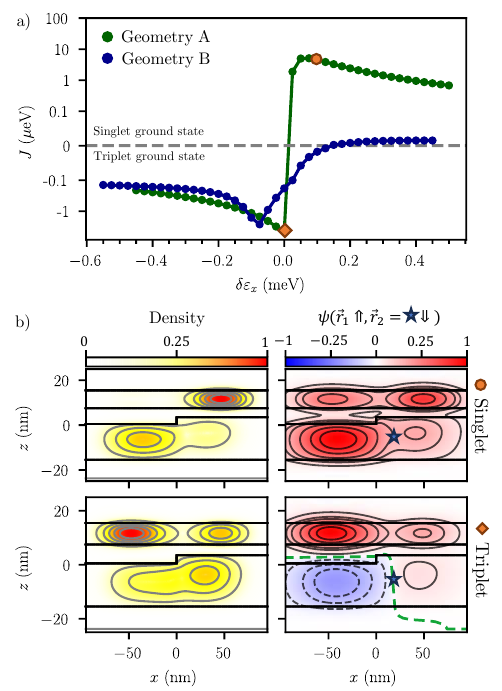}
\caption{Two-hole states of the $\pi$-flux plaquette. a) Singlet-triplet splitting $J=E_T-E_S$ as a function of the in-plane detuning $\delta\epsilon_x$ of the two top-well QDs (virtual gate of Table~\ref{tab:virtual}). The results are provided for both geometries in Fig. \ref{fig:plaquette_device}, and  $J<0$ corresponds to a triplet ground state. b) Two-hole ground states of Geometry A at $\delta\epsilon_x=0$ [triplet, orange diamond in a), shown in the second row] and 0.1 meV [singlet, orange circle in a), shown in the first row]. The left subplots provide the normalized two-particle density, while the two right subplots show the two-particle wavefunction amplitude for the first hole (dominant spin $+3/2$), when the second hole is fixed at $(x=17,z=-5)$ nm (blue star). The color scales are square root to facilitate the visualization of the amplitude in the bottom well. The dashed green line highlights the zero isoline.}
\label{fig:plaquette_results}
\end{figure}

We first consider a barrier whose thickness differs beneath two otherwise identical vertical double QDs (Geometry A in Fig.~\ref{fig:plaquette_device}). The top Ge well is 8 nm thick. The SiGe barrier thins from 7 nm under the left plunger to 4 nm under the right one, and the bottom well correspondingly thickens from 16 to 19 nm. The two columns thus lie on opposite sides of the tunneling cancellation of Fig. \ref{fig:tc}a: the left vertical coupling is negative, whereas the right vertical coupling and the two lateral couplings are positive. With a single negative coupling, the plaquette has $\varphi_\square=\pi$.

We characterize the magnetic ground state by the singlet-triplet splitting $J=E_T-E_S$, where $E_S$ is the energy of the lowest singlet and $E_T$ corresponds to the three degenerate levels of the lowest triplet. A negative $J$ thus signals a triplet ground state. 

Figure~\ref{fig:plaquette_results}a shows $J$ as a function of the energy detuning between the two QDs of the top well ($\delta \epsilon_x$). This detuning is defined as a virtual gate that shifts asymmetrically the energies of QD1 and QD2 ($\epsilon_{1}=\epsilon_{1}^{(0)}+\delta \epsilon_x/2$ and $\epsilon_{2}=\epsilon_{2}^{(0)}-\delta \epsilon_x/2$) while keeping the QDs of the bottom well ($\epsilon_3,\epsilon_4$) fixed.  More details about the virtualization (with a parametrization as a function of  the real gates) can be found in Appendix \ref{app:virtual}. 

We choose $\delta \epsilon_x$ as an illustrative one-dimensional cut through the multidimensional voltage space because it provides effective control over the charge distribution across the array. Nevertheless, this cut captures only part of the full parameter-space dependence, which is explored in an extended two-dimensional mapping of $J$ presented in Appendix~\ref{app:maps}.

For $\delta \epsilon_x=0$ \footnote{$V_{C1}^{(0)}=-162.20$ mV, $V_{C2}^{(0)}=-222.15$ mV, $V_{T1}=V_{B1}=-43.42$ mV, $V_{T2}=V_{B2}=56.94$ mV, and all other gates are grounded.}, the ground state is indeed a triplet, with $J\simeq-4.4~\mu$eV. Increasing $\delta \epsilon_x$ turns it into a singlet near $\delta \epsilon_x\simeq0.02$ meV, and $J\simeq4.5$~$\mu$eV at $0.1$ meV (orange circle). A fixed pattern of tunnel-coupling signs thus allows the magnetic ground state to be switched electrically.

The two-hole density and wavefunctions of the singlet and triplet states are compared in Fig.~\ref{fig:plaquette_results}b. The left maps show the normalized hole density $\rho(\boldsymbol r)$ of the two-hole state. In the triplet, the density extends over all four dots, a necessary condition to effectively probe all tunnel couplings and for the loop phase to play a role (see Appendix \ref{app:triplet}). In the singlet, by contrast, the density is mainly localized in the top-right and bottom-left dots. This configuration results from the competition between electrostatic detuning in the top well, which attracts one hole to the top-right dot, and Coulomb repulsion, which favors placing the second hole in the diagonally opposite bottom-left dot.

The right maps in Fig.~\ref{fig:plaquette_results}b show the two-hole wavefunction amplitude
\begin{equation}\label{eq:plaq_pair}
 \psi(\boldsymbol r_1\Uparrow,\boldsymbol r_2\Downarrow),
\end{equation}
as a function of the position $\boldsymbol r_1$ of one hole, with the other fixed at the $\boldsymbol r_2$ marked by the star in Fig.~\ref{fig:plaquette_results}b. Here $\Uparrow$ and $\Downarrow$ denote the dominant HH components, with $J_z=\pm3/2$. At zero magnetic field this amplitude can be chosen real. The exchange symmetry of each state shows up at the star position. The triplet amplitude must be antisymmetric under the exchange of the two positions, $\psi(\boldsymbol r_1\Uparrow,\boldsymbol r_2\Downarrow)=-\psi(\boldsymbol r_2\Uparrow,\boldsymbol r_1\Downarrow)$. This antisymmetry forces the amplitude to vanish when the two holes sit at the same position: the nodal line (dashed green) must then pass through the star. This is indeed observed in Fig.~\ref{fig:plaquette_results}b for the triplet state. The singlet amplitude is instead symmetric under this exchange and can remain finite at the star position, where two holes of opposite pseudospin overlap. In Fig.~\ref{fig:plaquette_results}b, the wavefunction amplitude for the singlet is indeed finite there, and it does not even have a node. In both cases the complete two-hole state, including the pseudospin, is antisymmetric, as required for fermions.

\subsubsection{Inhomogeneous in-plane confinement}\label{sec:plaquette_confinement}

The geometry discussed in the previous section serves as an illustrative example of the physics, yet it might be challenging to fabricate experimentally. An alternative, easier-to-realize device design emerges from the results in Fig. \ref{fig:tc}b. In this section we study a $2 \times 2$ plaquette with a uniform SiGe barrier yet different gate diameters (Geometry B in Fig.~\ref{fig:plaquette_device}). The tighter confinement beneath a smaller plunger reverses the sign of the vertical tunnel coupling, while the larger plunger retains a positive one. We use plungers of 50 and 150 nm diameter on an 8/5.5/16 nm Ge/SiGe/Ge stack, which reproduces the same tunnel sign pattern as Geometry A. 

The exchange energy $J$ of this device is also shown in Fig.~\ref{fig:plaquette_results}a. The virtualization of $\delta \epsilon_x$  differs from that of geometry A owing to the asymmetry of the gate layout. The parametrization is included in Table \ref{tab:virtual} of Appendix \ref{app:virtual}. The ground state of geometry B is also a triplet at $\delta \epsilon_x=0$ \footnote{The gate voltages at this reference position are $V_{C1}^{(0)}=-250.38$ mV, $V_{C2}^{(0)}=-145.09$ mV, $V_{T1}^{(0)}=V_{B1}^{(0)}=-89.10$ mV, $V_{T2}^{(0)}=V_{B2}^{(0)}=83.91$ mV, $V_{L1}^{(0)}=1.40$ mV, $V_{R2}^{(0)}=4.60$ mV, $V_J^{(0)}=4.39$ mV.}. The minimum $J$ along the $\delta \epsilon_x$ axis is actually at $\delta \epsilon_x=-75$ $\mu$eV, with  $J\simeq-2.7~\mu$eV. Unlike for geometry A, $J$ remains very small at the singlet ground-state region ($\delta \epsilon_x>0.14$ meV). It is worth noting that $\delta \epsilon_x$ represents an illustrative 1D cut of a large multidimensional voltage space defined to highlight the existence of the triplet ground state. Reaching large, positive $J$ is trivial; it is routinely achieved in conventional in-plane double quantum dots by tuning the tunnel coupling with a dedicated gate (the $J$ gate in our case). Such a regime is also easily accessible in the double well devices discussed here (see Appendix \ref{app:maps}).

\subsubsection{Implications for quantum simulation}

From Eq. \eqref{eq:hubbard} it is clear that quantum-dot arrays can simulate Hubbard models in which the gates tune the on-site energies and the magnitudes of the tunnel couplings \cite{Hensgens2017,Dehollain2020}. The plaquettes studied here enable closed loops of tunnel couplings whose product is nontrivial. We have demonstrated that such a loop favors a two-hole triplet, which can be tuned into a singlet all-electrically through detuning.

These results have several implications for quantum simulation. First, the triplet is a property of a closed loop rather than of a pair of dots: it arises from the interference of tunneling paths. The plaquettes are thus minimal settings to study magnetism driven by charge motion and its dependence on the loop phase. Such kinetic magnetism underlies the Nagaoka ferromagnetism observed with three electrons in a quantum-dot plaquette, which is lost when the loop is opened into a chain \cite{Dehollain2020}, and the magnetic polarons that form around mobile dopants in cold-atom simulators \cite{Lebrat2024}.

In larger bilayer arrays, such plaquettes could also be used to investigate how engineered loop phases organize charge motion and magnetic correlations~\cite{Buterakos2023}. A well-isolated triplet manifold also behaves as an effective spin-1 unit, whose moment can be switched off by detuning into the singlet. A weak, approximately isotropic antiferromagnetic coupling between such units could lead to a spin-1 chain in the Haldane regime \cite{Haldane1983,Shim2010}, provided that the residual splittings within each triplet remain smaller than the interplaquette coupling, itself smaller than the gap to the other states of the plaquette. Establishing this hierarchy, together with charge stability and a controlled coupling between plaquettes, is the next step from the magnetic units studied here toward a correlated fermionic simulator.

\section{Conclusions}
We have studied vertically-stacked Ge quantum dots from the heterostructure design to their operation as spin qubits and as building blocks for fermionic quantum simulation. The combination of a 10 nm top well and a 16 nm bottom well provides an optimal, electrically accessible vertical double QD. The inter-well tunnel coupling varies non-monotonically with barrier thickness due to a virtual LH contribution that opposes direct HH tunneling, and can reverse its sign. Near the charge anticrossing, the orbital effect of the magnetic field makes tunneling spin dependent, which shapes the $g$ factors and enhances the electrical spin driving. The resulting trade-off between speed and coherence is favorable, with quality factors $Q_2^*\approx20$ for both dots.

The sign reversal in the vertical tunnel coupling provides two distinct routes to engineer a doubly-occupied $2 \times 2$ QD plaquette with a $\pi$ loop phase. A step in the SiGe barrier between the two wells yields different effective barrier thicknesses for the two vertical double quantum dots, and a two-hole triplet ground state with $J\simeq-4.4~\mu$eV. Similarly, asymmetric gate layouts can provide an unequal lateral confinement across a uniform barrier and also yield a triplet ground state with similar $J$ as a device of much lower fabrication complexity. In both devices a (virtual) gate pulse of the order of millivolts is sufficient to swap the magnetic state electrically. These plaquettes provide an enabling first step towards exploring kinetic and collective magnetism, and ultimately correlated fermionic quantum simulation, with Ge quantum dots.

\section*{Acknowledgments}

We thank Silvano De Franceschi, Kevin-P. Gradwohl and Ivo Rahlff for fruitful discussions. This work was supported by the ``France 2030'' program (PEPR PRESQUILE-ANR-22-PETQ-0002), by the French National Research Agency (project InGeQT),
and by the Horizon Europe Framework Program (grant agreement 101174557 QLSI2).
JCAU is supported by the Spanish Ministry of Science, Innovation, and Universities, Agencia Estatal de Investigación (AEI) through Grants CEX2024-001445-S (Severo Ochoa Centres of Excellence program), RYC2022-037527-I, and PID2023-148257NA-I00. Support from the CSIC Interdisciplinary Thematic Platform (PTI+) on Quantum Technologies (PTI-QTEP+) is also acknowledged. Part of the computational resources used in this work were provided by the Drago high-performance computing cluster, operated by the Scientific Computing Area of SGAI-CSIC.

\appendix

\section{Light-hole correction to the tunnel coupling} \label{app:tc}
To isolate the mechanism behind the dip in Fig.~\ref{fig:tc}a, we consider two identical wells with uniform Luttinger parameters $\gamma_1$, $\gamma_2$, and $\gamma_3$. Along $z$, the HH states of the double well have an even (bonding) envelope $h_b(z)$ and an odd (antibonding) envelope $h_a(z)$, with energies $E_b^h$ and $E_a^h$. Their splitting defines the bare HH tunnel coupling, $2\tau_h=E_a^h-E_b^h>0$. The LH states have envelopes $l_n(z)$ and energies $E_n^l$. In a quantum dot, the lateral motion couples HH and LH states through the Luttinger-Kohn term $S\propto k_\parallel k_z$. Eliminating the LH states to second order in $S$ yields an effective lateral Hamiltonian for each HH state $s=b,a$ \cite{Michal2021},
\begin{equation}\label{eq:mass}
 H_{\parallel,s}=\frac{\hbar^2}{2m_0}
 (\gamma_1+\gamma_2-\gamma_{h,s})k_\parallel^2+V_{\rm dot},
\end{equation}
where $m_0$ is the free-electron mass, $k_\parallel^2=k_x^2+k_y^2$, and $V_{\rm dot}$ is the lateral confinement potential. The LH admixture enters as a correction to the in-plane mass,
\begin{equation}\label{eq:gamma}
 \gamma_{h,s}=\frac{6\gamma_3^2\hbar^2}{m_0}
 \sum_n\frac{|\langle h_s|k_z|l_n\rangle|^2}{E_n^l-E_s^h},
\end{equation}
where the sum includes the LH continuum. This description holds when the HH-LH gaps are large compared with the mixing and lateral confinement energies.

The total energy of each HH state is the sum of its vertical energy $E_s^h$ and of the ground-state energy $E_{\parallel,s}$ of $H_{\parallel,s}$. The signed tunnel coupling, defined as half the splitting between the antibonding and bonding states, therefore satisfies $2\tau=2\tau_h+E_{\parallel,a}-E_{\parallel,b}$. When the two states share approximately the same lateral orbital, first-order perturbation theory in $\gamma_{h,a}-\gamma_{h,b}$ gives
\begin{equation}\label{eq:tunnel}
 \tau\simeq\tau_h-\frac{\hbar^2}{4m_0}\langle k_\parallel^2\rangle
 (\gamma_{h,a}-\gamma_{h,b}),
\end{equation}
where $\langle k_\parallel^2\rangle$ is evaluated in this orbital. The correction vanishes at $k_\parallel=0$ and grows with the lateral confinement. Parity determines which LH states contribute: the odd operator $k_z$ couples the bonding HH state to odd LH states and the antibonding HH state to even ones. In the regime of interest, the resulting matrix elements and energy denominators in Eq.~\eqref{eq:gamma} give $\gamma_{h,a}>\gamma_{h,b}$. The LH admixture therefore lowers the antibonding energy more than the bonding one and reduces $\tau$.

The balance between the two terms of Eq.~\eqref{eq:tunnel} depends on the barrier thickness and in-plane size of the vertical double quantum dot. The dependence on the latter is easily identifiable by the  $\braket{k_\parallel^2}$ dependence of the LH correction. Regarding the barrier thickness, it is important to note that along $z$ the LH mass $m_0/(\gamma_1+2\gamma_2)$ is smaller than the HH mass $m_0/(\gamma_1-2\gamma_2)$. The LH envelopes therefore penetrate deeper into the barrier, and the LH correction decays more slowly with barrier thickness than $\tau_h$. The negative correction can then overtake the small direct HH term, even though the LH admixture itself remains small. The charge gap measures $2|\tau|$, which accordingly shows a dip followed by a revival. In this symmetric model, $\tau<0$ means that the antibonding state is the ground state \cite{Climente2008,Doty2009}. The argument does not carry over to laterally coupled HH dots, because the in-plane HH mass $m_0/(\gamma_1+\gamma_2)$ is smaller than the LH mass $m_0/(\gamma_1-\gamma_2)$.

\section{Magnetotunneling and \texorpdfstring{$g$}{g} factors with vector potential contributions} \label{app:vector_pot}

\begin{figure}[t!]
\centering
\includegraphics[width=0.98\columnwidth]{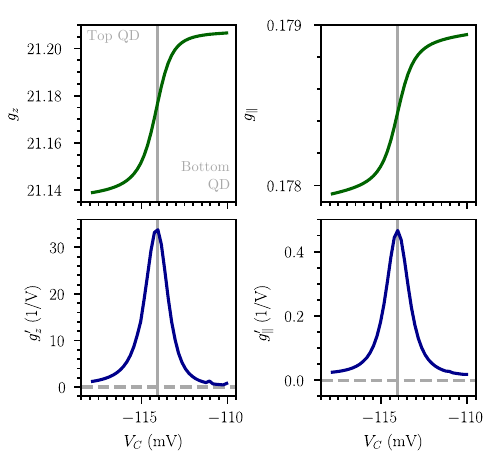}
\caption{Dependence of the out-of-plane ($g_z$) and in-plane ($g_\parallel$) $g$ factors and their derivatives ($g'_z$, $g'_\parallel$) on $V_C$ without including the vector potential in the calculation of the $\hat{g}$ matrices. The calculations are made for a device with $T_{\rm Top}=10$ nm, $T_{\rm Bot}=16$ nm, and $T_{\rm SiGe}=4$ nm. The solid vertical lines mark the position of the double quantum dot anticrossing, and the horizontal dashed line marks the sweet-spot condition ($g'=0$).}
\label{fig:g_noA}
\end{figure}

This Appendix traces the extrema of the $g$ factors in Fig.~\ref{fig:g} to spin-dependent magnetotunneling, starting from the symmetric (same thickness) double well treated in Appendix~\ref{app:tc}. We use real vertical envelopes and the gauge $(A_x,A_y,A_z)=z(B_y,-B_x,0)+B_z(-y,x,0)/2$, with $z=0$ at the barrier midpoint. The Zeeman Hamiltonian is $2\mu_B\sum_i B_i(\kappa J_i+qJ_i^3)$, where $J_i$ ($i=x,y,z$) are the spin-$3/2$ matrices along the cubic axes, and $\kappa$ and $q$ are the isotropic and cubic Zeeman parameters, with $q=0.06$ in the simulations. The HH-LH mixing enters through the vertical matrix elements
\begin{equation}\label{eq:matrix_elements}
\begin{aligned}
 O_{sn}&=\langle h_s|l_n\rangle,&
 M_{sn}&=\langle h_s|\partial_z|l_n\rangle,\\
 Z_{sn}&=\langle h_s|z|l_n\rangle,&
 V_{sn}&=\langle h_s|z\partial_z+\partial_z z|l_n\rangle.
\end{aligned}
\end{equation}
The elements $O_{sn}$ and $V_{sn}$ connect envelopes of the same vertical parity, whereas $M_{sn}$ and $Z_{sn}$ connect envelopes of opposite parity. The bonding HH state thus couples to even LH states through $O_{sn}$ and $V_{sn}$, and to odd LH states through $M_{sn}$ and $Z_{sn}$; the opposite holds for the antibonding state.

Besides $\gamma_{h,s}$ in Eq.~\eqref{eq:gamma}, the $g$ factors involve the following sums over LH subbands, which extend the symmetric-well treatment of Refs.~\cite{Michal2021,Miserev2017} to finite confinement:
\begin{align}
 \frac{1}{\Delta_{{\rm eff},s}}
 &=\sum_n\frac{O_{sn}^2}{E_n^l-E_s^h},\label{eq:gap}\\
 \eta_{h,s}
 &=\Delta_{{\rm eff},s}\sum_n\frac{2Z_{sn}M_{sn}}{E_n^l-E_s^h},\label{eq:eta}\\
 \delta_{4,s}
 &=\frac{2\gamma_3\hbar^2\Delta_{{\rm eff},s}}{m_0}
   \sum_n\frac{M_{sn}^2}{(E_n^l-E_s^h)^2},\label{eq:delta4}\\
 \widetilde\kappa_s
 &=\kappa-\gamma_3\Delta_{{\rm eff},s}
   \sum_n\frac{O_{sn}V_{sn}}{E_n^l-E_s^h}
   -\frac{\gamma_3}{\gamma_2}\kappa\delta_{4,s}.
 \label{eq:kappa}
\end{align}
All sums include the LH continuum. The effective gap $\Delta_{{\rm eff},s}$ accounts for the different HH and LH envelopes in finite wells. The parameter $\eta_{h,s}$ and the $O_{sn}V_{sn}$ term in $\widetilde\kappa_s$ are orbital corrections induced by the vector potential, and $\delta_{4,s}$ collects the processes that combine two HH-LH couplings with the Zeeman interaction.

For a lateral orbital aligned with the axes $x\parallel[100]$ and $y\parallel[010]$, the diagonal in-plane $g$ factors of state $s$ generalize those of Ref.~\cite{Uriel2023} to
\begin{equation}\label{eq:ginplane}
\begin{aligned}
 g_{xx}^{s}\simeq{}&3q+\frac{6\hbar^2}{m_0\Delta_{{\rm eff},s}}\Big[
 (\gamma_2\widetilde\kappa_s-2\gamma_3^2\eta_{h,s})\langle k_x^2\rangle_s\\
 &\hspace{3em}-(\gamma_2\widetilde\kappa_s-2\gamma_2\gamma_3\eta_{h,s})\langle k_y^2\rangle_s\Big],\\
 g_{yy}^{s}\simeq{}&-3q-\frac{6\hbar^2}{m_0\Delta_{{\rm eff},s}}\Big[
 (\gamma_2\widetilde\kappa_s-2\gamma_3^2\eta_{h,s})\langle k_y^2\rangle_s\\
 &\hspace{3em}-(\gamma_2\widetilde\kappa_s-2\gamma_2\gamma_3\eta_{h,s})\langle k_x^2\rangle_s\Big].
\end{aligned}
\end{equation}
The out-of-plane $g$ factor, including the correction from the normalization of the HH state, is
\begin{equation}\label{eq:goutplane}
\begin{aligned}
 g_{zz}^{s}\simeq{}&6\kappa+\frac{27}{2}q-2\gamma_{h,s}\\
 &-\frac{12\gamma_2\gamma_3\hbar^2}{m_0\Delta_{{\rm eff},s}}
       \langle k_\parallel^2\rangle_s
 -\frac{6\kappa\gamma_3\hbar^2\delta_{4,s}}{m_0\Delta_{{\rm eff},s}}
       \langle k_\parallel^2\rangle_s.
\end{aligned}
\end{equation}
Here $\langle\cdot\rangle_s$ denotes the expectation value in the lateral orbital of state $s$, and $k_\parallel^2=k_x^2+k_y^2$ as in Appendix~\ref{app:tc}. Equations~\eqref{eq:ginplane} and \eqref{eq:goutplane} keep the leading HH-LH processes and the direct $q$ term; the full calculation also includes the mixing corrections proportional to $q$ and further virtual orbital processes.

Each term can be traced to the Luttinger--Kohn couplings $S\propto k_\parallel k_z$ and $R\propto k_\parallel^2$. For an out-of-plane field, two $S$ couplings reverse the vertical parity twice and produce the $-2\gamma_{h,s}$ term, while two $R$ couplings preserve parity and give the term proportional to $\gamma_2\gamma_3/\Delta_{{\rm eff},s}$. For an in-plane field, the vector potential adds the couplings $\delta R\propto zk_\parallel$ and $\delta S\propto zk_z+k_z z$. The $S$--$\delta R$ processes reverse parity twice and produce $\eta_{h,s}$, whereas the $\delta S$--$R$ processes preserve parity and produce the $O_{sn}V_{sn}$ correction in $\widetilde\kappa_s$. The remaining contributions to $\widetilde\kappa_s$ combine the Zeeman interaction with $R$, or with two $S$ couplings; the latter carry a weight $\gamma_3^2$, which explains the factor $\gamma_3/\gamma_2$ in Eq.~\eqref{eq:kappa}. Both in-plane $g$ factors thus collect several channels that involve different LH intermediate states.

These $g$ factors are signed quantities, with $g_\parallel=g_{xx}>0$ in the regime of Fig.~\ref{fig:g}. The in-plane orbital response opposes the direct Zeeman contribution and is stronger in the bonding state, which lowers $g_\parallel^b$ below $g_\parallel^a$. Conversely, $\gamma_{h,b}<\gamma_{h,a}$ raises $g_{zz}^b$ above $g_{zz}^a$. Parity only selects which LH states participate; the signs and magnitudes of the corrections follow from the sums above and from their lateral weights.

The bonding and antibonding states thus have different $g$ matrices, $\hat g^b$ and $\hat g^a$. In the basis of the states localized in the bottom and top wells, their average acts as a common local $g$ matrix, and their difference as a magnetic correction to the tunnel coupling:
\begin{equation}\label{eq:local_tunnel}
 \bar g=\frac{\hat g^b+\hat g^a}{2},\qquad
 \hat g_T=\frac{\hat g^b-\hat g^a}{2}.
\end{equation}
The matrix $\hat g_T$ describes spin-dependent magnetotunneling \cite{Rodriguez2026}: a field $B_\alpha$ along a principal direction $\alpha$ changes the tunnel coupling to $\tau\mp\mu_B B_\alpha g_{T,\alpha}/2$ for the two pseudospin projections. Its leading out-of-plane contribution, due to the $S$ coupling, is $g_{T,z}^{(S)}=\gamma_{h,a}-\gamma_{h,b}$. Interestingly, the same quantity controls the LH correction to the tunnel coupling in Eq.~\eqref{eq:tunnel}. In plane, the bonding--antibonding difference of Eq.~\eqref{eq:ginplane} gives $g_{T,\parallel}<0$ in the regime considered, mostly through the $\eta_{h,s}$ terms.

In the actual devices the top and bottom wells have different thicknesses, which relaxes the vertical-parity selection rules and makes the local $g$ matrices of the two wells different. We define the detuning $\varepsilon=E_{\rm Bot}-E_{\rm Top}$ between the HH levels of the two wells, the average $\bar g=(\hat g_{\rm Bot}+\hat g_{\rm Top})/2$, and the difference $\delta\hat g=(\hat g_{\rm Bot}-\hat g_{\rm Top})/2$. For these vertically aligned dots, a basis can be chosen in which tunneling at zero field conserves the pseudospin. Keeping one Kramers pair per well, the $g$ matrix of the lower orbital branch is then \cite{Rodriguez2026}
\begin{equation}\label{eq:gdetuning}
 \hat g^-=\bar g-\frac{\varepsilon}{\Omega}\delta\hat g
                  +\frac{2\tau}{\Omega}\hat g_T,
\end{equation}
with $\Omega=\sqrt{\varepsilon^2+4\tau^2}$. The first two terms interpolate between the local $g$ matrices of the two wells, and the last is weighted by the interwell coherence $2\tau/\Omega$, whose magnitude is maximal at resonance. For $\tau>0$, a positive $g_{T,z}$ enhances $g_z$ near resonance and a negative $g_{T,\parallel}$ suppresses $g_\parallel$, as in Fig.~\ref{fig:g}. If the coefficients are held fixed across the narrow anticrossing region, the $g$ factors are stationary at
\begin{equation}\label{eq:sweetspot}
 \varepsilon_\alpha^*=-\frac{2\tau\delta g_\alpha}{g_{T,\alpha}},
 \qquad \alpha=z,\parallel.
\end{equation}
The two extrema are thus displaced from the charge resonance by different amounts, set by the difference between the local $g$ factors. Without $\hat g_T$, Eq.~\eqref{eq:gdetuning} reduces to a monotonic interpolation. The slow voltage dependence of the coefficients, neglected here, can shift the extrema further.

Finally, Fig.~\ref{fig:g_noA} shows the same calculation as Fig.~\ref{fig:g} with the vector potential removed ($\boldsymbol A=0$), keeping only the Zeeman Hamiltonian. Both $g$ factors then evolve essentially monotonically through the charge transition, and the extrema of Fig.~\ref{fig:g} disappear. Their values are close to the direct HH Zeeman response, with in particular $g_\parallel\simeq3q$. Setting $\boldsymbol A=0$ suppresses the orbital corrections to the local $g$ factors as well as to $\hat g_T$. The comparison therefore shows that the near-resonant features have an orbital origin, while the analysis above identifies spin-dependent magnetotunneling as the channel through which they arise.

\section{Rabi frequency anisotropy}\label{app:anisotropy}

\begin{figure}[t!]
\centering
\includegraphics[width=0.98\columnwidth]{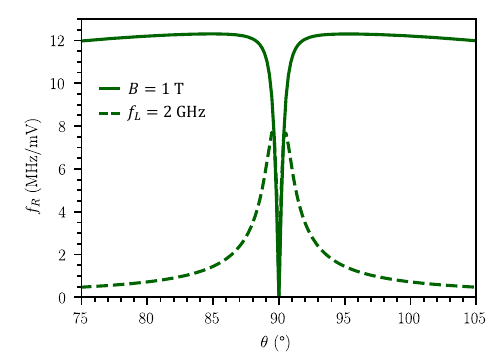}
\caption{Dependence of the Rabi frequency on $\theta$ at $V_C= -112$ mV for a device with $T_{\rm Top}=10$ nm, $T_{\rm Bot}=16$ nm and $T_{\rm SiGe}=4$ nm. The solid line corresponds to $B=1$ T, while for the dashed line $B$ is set so as to have constant $f_L=2$ GHz for all magnetic field orientations.}
\label{fig:fR_anis}
\end{figure}

In this Appendix we show the dependence of $f_R$ on the magnetic field orientation. Due to the circular symmetry, all in-plane directions are approximately equivalent. Therefore, we only calculate the dependence on the angle $\theta$, with $\boldsymbol{B}$ arbitrarily fixed in the $xz$ plane. The results are shown in Fig. \ref{fig:fR_anis}, where we provide both the $f_R$ anisotropy at fixed $B=1$ T and at fixed $f_L=2$ GHz. 

The data support the analytical model and the claims of the main text: the Rabi frequency drops to zero for purely in-plane magnetic fields ($\theta=90^\circ$), yet displays a maximum at $\theta_{\rm max} = \tan^{-1}(g_z/g_\parallel)\approx 89^\circ$ when plotted at fixed Larmor frequency. The position of the maximum at fixed $B$ is actually displaced, as expected, to $\theta_{\rm max} = \tan^{-1}(\sqrt{g_z/g_\parallel})\approx 85^\circ$, and follows a much smoother decay.

\section{Triplet ground states in quadruple QD plaquettes}\label{app:triplet}

The familiar exchange interaction between two singly occupied dots favors a singlet whatever the sign of $\tau$ ($J \propto \tau^2$). To demonstrate why the sign of a vertical coupling does matter in a plaquette, let us consider the four-site model of Eq.~\eqref{eq:hubbard}, and assume that the vertical couplings $\tau_{41}$ and $\tau_{23}$ are much weaker than the lateral couplings $\tau_{12}$ and $\tau_{34}$. Under these assumptions, it is convenient to initially define the system without vertical tunneling ($\tau_{41}=\tau_{23}=0$), and treat them perturbatively later. Let us also assume that inter-well Coulomb repulsions are weaker than intra-well ones, so that the lowest-in-energy charge states include one hole at each well. 

In the absence of vertical tunneling, the ground states of the model in Eq.~\eqref{eq:hubbard} are a singlet (upper sign) and a triplet (lower sign):
\begin{equation}\label{eq:psi0}
\begin{aligned}
 |\Psi_{S_g,T_g}\rangle=\tfrac{1}{\sqrt2}\bigl[&a_{13}\bigl(|{\Uparrow},0,{\Downarrow},0\rangle\mp |{\Downarrow},0,{\Uparrow},0\rangle\bigr)\\
 &+a_{24}\bigl(|0,{\Uparrow},0,{\Downarrow}\rangle\mp |0,{\Downarrow},0,{\Uparrow}\rangle\bigr)\\
 &+a_{14}\bigl(|{\Uparrow},0,0,{\Downarrow}\rangle\mp |{\Downarrow},0,0,{\Uparrow}\rangle\bigr)\\
 &+a_{23}\bigl(|0,{\Uparrow},{\Downarrow},0\rangle\mp |0,{\Downarrow},{\Uparrow},0\rangle\bigr)\bigr].
\end{aligned}
\end{equation}
Here we write the states as kets that list the occupation of dots 1 to 4: $0$ for an empty dot, $\Uparrow$ or $\Downarrow$ for one hole of that pseudospin, and $\Uparrow\Downarrow$ for two holes on the same dot. $a_{ij}$ is the amplitude of the charge configuration with the top hole on dot $i$ and the bottom hole on dot $j$. They can be chosen real, and $a_{13}a_{24}$ has the sign of $\tau_{12}\tau_{34}$: for positive lateral couplings, all four have the same sign, as in a bonding state. This sign links the interference discussed below to the loop product of Eq.~\eqref{eq:loop_phase}.

Coulomb repulsion favors the configurations with the holes farthest apart, $|a_{13}|,|a_{24}|>|a_{14}|,|a_{23}|$. In a left-right symmetric plaquette, $|a_{13}|=|a_{24}|$ and $|a_{14}|=|a_{23}|$, whereas in our devices the two columns differ, and these amplitudes differ as well. The singlet and the triplet states are degenerate ($J= E_{T_g}-E_{S_g} = 0$), as without vertical tunneling the two holes cannot be exchanged.

Finite vertical tunnel couplings $\tau_{41}$ and $\tau_{23}$ couple the basis states in Eq.~\eqref{eq:psi0} with states of doubly-occupied wells, through the vertical-tunneling part of Eq.~\eqref{eq:hubbard},
\begin{equation}\label{eq:Hv}
 H_v=-\sum_\sigma\bigl(\tau_{41}c^\dagger_{4\sigma}c_{1\sigma}+\tau_{23}c^\dagger_{2\sigma}c_{3\sigma}+{\rm H.c.}\bigr).
\end{equation}
For instance, the top hole may tunnel to the empty site of the bottom well through the matrix elements
\begin{equation}\label{eq:hops}
\begin{aligned}
 \langle 0,0,{\Downarrow},{\Uparrow}|H_v |{\Uparrow},0,{\Downarrow},0\rangle&=\tau_{41},\\
 \langle 0,0,{\Uparrow},{\Downarrow}|H_v |0,{\Uparrow},0,{\Downarrow}\rangle&=-\tau_{23},
\end{aligned}
\end{equation}
and likewise for equivalent flipped pseudospin states \footnote{The relative minus sign between the two channels is the fermionic fingerprint of the spin interchange.}. This couples the singlet and triplet ground states to bottom-well excited states of the same total pseudospin,
\begin{equation}\label{eq:intermediate1}
\begin{aligned}
 \langle S_{34}|H_v|\Psi_{S_g}\rangle&=-(a_{13}\tau_{41}+a_{24}\tau_{23}),\\
 \langle T_{34}|H_v|\Psi_{T_g}\rangle&=a_{13}\tau_{41}-a_{24}\tau_{23},
\end{aligned}
\end{equation}
where the intermediate states $|S_{34}\rangle$ (upper sign) and $|T_{34}\rangle$ (lower sign) are the singlet and the triplet $(|0,0,{\Uparrow},{\Downarrow}\rangle\mp |0,0,{\Downarrow},{\Uparrow}\rangle)/\sqrt2$ with one hole on each bottom dot.

Equivalently, the bottom hole can tunnel to the empty site of the top well, and the resulting states couple to the ground ${S_g},{T_g}$ through  
\begin{equation}\label{eq:intermediate2}
\begin{aligned}
 \langle S_{12}|H_v|\Psi_{S_g}\rangle&=-(a_{13}\tau_{23}+a_{24}\tau_{41}),\\
 \langle T_{12}|H_v|\Psi_{T_g}\rangle&=-(a_{13}\tau_{23}-a_{24}\tau_{41}),
\end{aligned}
\end{equation}
where $|S_{12}\rangle$ and $|T_{12}\rangle$ are the singlet and the triplet $(|{\Uparrow},{\Downarrow},0,0\rangle\mp|{\Downarrow},{\Uparrow},0,0\rangle)/\sqrt2$ with one hole on each top dot.

Both the singlets $|S_{34}\rangle$, $|S_{12}\rangle$ and the triplets $|T_{34}\rangle$, $|T_{12}\rangle$ are excited eigenstates of the model in the absence of vertical coupling, lying at $E_{S_{34}}$, $E_{S_{12}}$ and $E_{T_{34}}$, $E_{T_{12}}$; with $E_{S_{34}}<E_{T_{34}}$ (and $E_{S_{12}}<E_{T_{12}}$) due to intra-well exchange interaction \footnote{The $|S_{34}\rangle$ is indeed mixed with the doubly occupied states $|0,0,{\Uparrow\Downarrow},0\rangle$ and $|0,0,0,{\Uparrow\Downarrow}\rangle$, which the Pauli principle excludes for the triplet (the same applies for the top well states).}. 

As mentioned above, the exchange of the quadruple QD plaquette is zero in the absence of vertical tunneling ($J= E_{T_g}-E_{S_g} = 0$). We can nonetheless make use of second-order perturbation theory to estimate the energy corrections to $E_{T_g}-E_{S_g}$ brought by the coupling terms listed in Eqs. \ref{eq:intermediate1} ($\delta J_{34}$) and \ref{eq:intermediate2} ($\delta J_{12}$). Altogether, $J\simeq\delta J_\text{12}+\delta J_\text{34}$, with
\begin{gather}
\delta J_{12}=\frac{(a_{13}\tau_{23}+a_{24}\tau_{41})^2}{E_{S_{12}}-E_{S_g}}
        -\frac{(a_{13}\tau_{23}-a_{24}\tau_{41})^2}{E_{T_{12}}-E_{T_g}},\label{eq:Jeff}\\
 \delta J_{34}=\frac{(a_{13}\tau_{41}+a_{24}\tau_{23})^2}{E_{S_{34}}-E_{S_g}}
        -\frac{(a_{13}\tau_{41}-a_{24}\tau_{23})^2}{E_{T_{34}}-E_{T_g}}.\nonumber
\end{gather}
Equation~\eqref{eq:Jeff} neglects the perturbative contributions of doubly-occupied states (of the type $|{\Uparrow\Downarrow},0,0,0\rangle$), valid if the charging energy $U_i$ is large compared with the tunnel couplings $\tau_{ij}$ and the dots are sufficiently detuned in their chemical potentials $|\epsilon_i|\ll U_i$.

Equation~\eqref{eq:Jeff} shows that the sign of a tunnel coupling matters only through interference. With a single path, e.g., for an open loop ($\tau_{23}=0$) or for $a_{24}=0$, both $\delta J_{34}$ and $\delta J_{12}$ are positive whatever the sign of the tunnel couplings, as for two singly occupied dots. With a closed loop, however, the outcome depends on the relative sign of the two path amplitudes, ${\rm sign}(a_{13}a_{24}\tau_{23}\tau_{41})$, which is that of the loop product $\tau_{12}\tau_{23}\tau_{34}\tau_{41}$ of Eq.~\eqref{eq:loop_phase}. For all-positive (or all-negative) tunnel links ($\varphi_\square=0$), the paths interfere constructively in the singlet terms (first terms in Eq.~\eqref{eq:Jeff}) and destructively in the triplet terms (second terms in Eq.~\eqref{eq:Jeff}), always yielding $J>0$ and thus a singlet ground state. With a single negative (or a single positive) tunnel link ($\varphi_\square=\pi$), however, the triplet terms can outweigh the singlet ones to yield $J<0$ and a triplet ground state when the two path amplitudes are close in magnitude, $|a_{13}\tau_{41}|\simeq|a_{24}\tau_{23}|$ and $|a_{13}\tau_{23}|\simeq|a_{24}\tau_{41}|$, i.e., when both diagonal configurations carry sizable weight and the two-hole density is delocalized over the four sites.

In the example of Geometry~A of the main text, at $\delta\epsilon_x=0$, the full configuration interaction calculation indeed finds the holes delocalized across the four sites in the ground state density, which indeed has a triplet character. At $\delta\epsilon_x=0.1$ meV, the two holes are mostly shared between sites 2 and 4 ($a_{13}\approx 0$), and the ground state is a singlet. The FCI calculations capture extra phenomena beyond the simplified analytical model of this Appendix (for instance the diagonal couplings), but the observed qualitative agreement indicates that the proposed model is able to capture and explain the main physics shown in the main text. 

\section{Virtual-gate definitions}\label{app:virtual}

\begin{table}[t!]
\caption{Virtual gates definition. Physical gate voltages (in mV) needed to shift by 1 meV the detuning ($\delta \epsilon_x$) and average energy ($\delta \epsilon_z$) of the top well QDs (QD1 and QD2) while keeping the levels of the bottom dots fixed. }
\label{tab:virtual}
\begin{ruledtabular}
\begin{tabular}{lrrrr}
 & \multicolumn{2}{c}{Geometry A} & \multicolumn{2}{c}{Geometry B}\\
 & $\delta \epsilon_{\rm x}$ & $\delta \epsilon_{\rm z}$ & $\delta \epsilon_{\rm x}$ & $\delta \epsilon_{\rm z}$\\
\hline
$\delta V_{C1}$ & 10.98 & 13.37 & 21.81 & 26.40\\
$\delta V_{C2}$ & $-$11.38 & 14.64 & $-$5.25 & 7.00\\
$\delta V_{T1}$=$\delta V_{B1}$ & $-$13.70 & $-$9.09 & $-$11.38 & $-$7.65\\
$\delta V_{T2}$=$\delta V_{B2}$ & 14.19 & $-$11.79 & 14.11 & $-$10.70\\
\end{tabular}
\end{ruledtabular}
\end{table}

In this Appendix we detail the definition of the virtual gates used for the $2\times2$ plaquettes. We define virtual gates to facilitate the control of charge distribution across the four quantum dots. To do so, we transform the (delocalized) eigenstates of the quadruple QD plaquette to the corresponding maximally localized Wannier functions~\footnote{These are the eigenstates of the position operators projected onto the four lowest Kramers doublets: $z$ separates the two wells, then $x$ the two dots of each well (this follows Refs.~\cite{Rodriguez2026, kalo2026} using position operators instead of detuning operators).}, such that we can extract an estimate of the energy levels of each individual dot ($\epsilon_1$, $\epsilon_2$, $\epsilon_3$ and $\epsilon_4$). We then compute $\Lambda_{ig}=\partial\epsilon_i/\partial V_g$ for $g \in [C1,C2,T1=B1,T2=B2]$ and $i\in[1,4]$; and extract, for each individual dot, the combination of gate voltages that shift each level independently by solving $\delta\boldsymbol{V}=\Lambda^{-1}\delta\boldsymbol{\epsilon}$. The matrix $\Lambda$ is evaluated once for each geometry, at the bias point taken as the origin of the level shifts ($\delta\boldsymbol{\epsilon}=0$), and the resulting combinations of gate voltages are used over the whole maps of Fig.~\ref{fig:maps}.

We choose to define the two orthogonal virtual gates $\delta \epsilon_z= (\delta \epsilon_1 + \delta \epsilon_2)/2$ and $\delta \epsilon_x = (\delta \epsilon_1 - \delta \epsilon_2)$ to control the average energy and detuning of QD1 and QD2 (top well), while keeping QD3 and QD4 fixed ($\delta \epsilon_3=\delta \epsilon_4 =0$). This definition of gate virtualization allows independent control of the intra-well detuning of the top well (through $\delta \epsilon_x$, data shown in the main text) and the inter-well detuning (through $\delta \epsilon_z$, data shown in Appendix \ref{app:maps}). While this choice is arbitrary and other definitions would also be valid, we found that it offers good control over the charge distribution across the array, and consequently on the spin character of the ground state. The parametrization of the virtual gates for geometry A and geometry B is provided in Table \ref{tab:virtual}. 

The magnitudes and signs in Table~\ref{tab:virtual} follow from the lever arms. Each plunger acts 1.5 to 1.9 times more strongly on the top dot beneath it than on the bottom one, whereas the side gates act almost equally on both. Shifting a top dot at fixed bottom levels therefore requires pulsing a plunger and its side gates in opposite directions: their contributions cancel in the bottom well and leave a net shift in the top one. This partial cancellation makes the required voltages a few times larger than for an unconstrained shift.

\section{Extended mapping of the two-hole spin character in the quadruple quantum-dot plaquettes}\label{app:maps}

\begin{figure}[t!]
\centering
\includegraphics[width=0.5\textwidth]{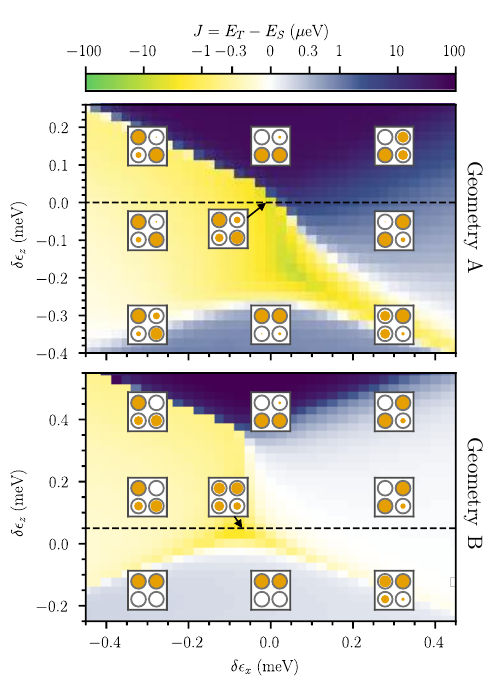}
\caption{Exchange maps of Geometry A and Geometry B: $J=E_T-E_S$ as a function of the in-plane detuning $\delta\epsilon_x$ and the vertical detuning $\delta\epsilon_z$ of the two top dots, with the levels of the bottom dots fixed (virtual gates of Table~\ref{tab:virtual}). The color scale is linear for $|J|<0.3~\mu$eV and logarithmic beyond. The dashed lines are the cuts of Fig.~\ref{fig:plaquette_results}a ($\delta \epsilon_z=0$ for geometry A, and $\delta \epsilon_z=50$ $\mu$eV for geometry B). The inset pictograms illustrate the hole occupation of each quantum-dot site in the $2\times2$ plaquettes. The orange filled area represents the hole occupation of each site, with its area proportional to the number of holes. A fully filled orange circle corresponds to one hole in that site.}
\label{fig:maps}
\end{figure}

In the main text we provided the dependence of $J$ on $\delta \epsilon_x$ at $\delta \epsilon_z=0$ (geometry A) and $\delta \epsilon_z=50$ $\mu$eV for geometry B. It indeed serves as an illustration of the existence of the triplet ground state, yet offers limited visibility of the different possible charge configurations in the double QD array, which play a key role in the spin character of the ground state (see discussion in Appendix \ref{app:triplet}). In Fig. \ref{fig:maps} we provide the full dependence of $J$ on the two virtual gates $\delta \epsilon_x$ and $\delta \epsilon_z$ for both geometries. The horizontal dashed lines highlight the 1D cuts discussed in the main text, and the insets illustrate the hole density distribution across the four sites of the array at selected bias points.

The full two-dimensional cartography reveals that the triplet ground state dominates mostly over the area of zero in-plane and vertical detuning. In line with the model in Appendix \ref{app:triplet} and the discussion therein, the triplet ground state requires charge delocalization across the entire array to effectively probe the $\pi$ phase. The regions with the largest negative $J$ indeed correspond to the maximal delocalization of the hole density (see insets in Fig. \ref{fig:maps}). Lateral detunings $\delta \epsilon_x$ do not induce inter-well charge transitions (for $\delta \epsilon_z \approx 0$, there is one hole per well), and it is the intra-well charge redistribution that drives the singlet-triplet transition reported in the main text. Conversely, the vertical detuning $\delta \epsilon_z$ rapidly confines the two holes at the top ($\delta \epsilon_z<0$) or bottom ($\delta \epsilon_z>0$) well. These charge transitions effectively break the loop condition and yield a standard, in-plane double quantum dot with the ground state being a singlet. The (positive) exchange energy of this conventional double quantum dot is much larger for the bottom well (upper part of the maps in Fig. \ref{fig:maps}) due to the weaker confinement. It is important to note that these maps are plotted at fixed $V_J$. Engineering a system with large positive exchange is straightforward even for the top well double quantum dot by simply increasing the tunnel coupling with the $J$ gate. Engineering a large negative exchange, however, requires a negative tunnel link and an effective charge distribution across the four sites, and calls for more careful calibration.

\bibliography{bib}

\end{document}